\documentclass[9pt,onecolumn,twoside]{opticajnl}
\journal{opticajournal} 

\setboolean{shortarticle}{false}

\usepackage[utf8]{inputenc}
\usepackage[T1]{fontenc}
\usepackage{graphicx}
\usepackage{dcolumn}
\usepackage{bm}
\usepackage{xcolor}
\usepackage{physics}
\usepackage{pifont}
\usepackage{verbatim}
\usepackage{fancyvrb}
\usepackage{ragged2e}
\usepackage{microtype}
\usepackage{subcaption}
\usepackage{tikz}
\usepackage{amsmath}

\title{Analytical approach to the self-healing of perfect optical vortex beams}

\author[1]{Bikash Kumar Das}
\author[2,*]{Camilo Granados}

\affil[1]{Theoretisch-Physikalisches Institut, Friedrich-Schiller-Universität Jena, Max-Wien-Platz 1, D-07743 Jena, Germany}
\affil[2]{Eastern Institute of Technology, Ningbo 315200, China}
\affil[*]{cagrabu@eitech.edu.cn}

\begin{abstract}
Spatially structured light possesses a self-healing property that enables it to partially restore its original intensity distribution, even after an obstacle has blocked a portion of its intensity. Perfect optical vortex beams, a class of structured light characterized by topological charge-independent intensity distribution and unique self-focusing capability, have found diverse applications. In this work, we derive a closed-form expression for the Fresnel propagation of a perfect optical vortex beam partially obstructed by an obstacle, and use it to describe the self-healing of the beam analytically. From this expression, we obtain the Poynting vector of the obstructed beam, whose radial component follows the evolution of the perfect optical vortex beam towards a Bessel--Gauss beam, while its azimuthal component carries the light that refills the shadow. The healing is governed by the ratio between the diffraction length of the obstacle and the distance at which the Bessel--Gauss beam forms. We show that the topological charge slows down the healing once the Bessel--Gauss beam forms and leaves an azimuthal modulation of its main ring that persists into the far field. We further investigate the influence of the obstacle size and the ring radius-to-half-ring width ratio of the beam on the self-healing process. An increase in the obstacle size delays the healing of the beam. Our analytical approach readily isolates how the beam and obstacle parameters each contribute to the self-healing process, and it can be generalized to elucidate the self-healing behavior of diverse structured light fields.

\end{abstract}

\setboolean{displaycopyright}{false} 

\begin{document}

\maketitle

\section{Introduction}
Self-healing, the ability of certain optical fields to reconstruct their transverse profile as they propagate beyond a partial obstruction, is what allows structured light to survive an imperfect optical path~\cite{Shen2022}. First established for non-diffracting beams~\cite{Bouchal1998}, where the unblocked components of the conical spectrum progressively refill the region shadowed by the obstacle~\cite{Litvin2009}, it has since been extended to Laguerre--Gaussian beams~\cite{Divakar2026}, although there the degree of healing  depends on the nature of the obstruction~\cite{Chabou2020}. A wave-optics treatment of this mechanism yields the minimum distance at which the reconstruction is complete~\cite{Aiello2014}, and has been generalized to any beam admitting an angular-spectrum representation~\cite{Aiello2017}. Self-healing has motivated applications in which the beam must propagate through an imperfect environment, including simultaneous optical micromanipulation in several planes, where the beam reconstructs after each obstruction~\cite{GarcesChavez2002}, obstruction-tolerant free-space links based on orbital angular momentum (OAM) multiplexing~\cite{Ahmed2016,Li2017}, underwater propagation~\cite{Zhao2019}, and light-sheet microscopy in scattering media~\cite{Fahrbach2010}. Self-healing has also been demonstrated in the quantum regime, through the recovery of entanglement after an obstruction~\cite{McLaren2014}, and in the laser source itself, where vortex arrays correct defects in their topological charge (TC)~\cite{Piccardo2022}.

Conventional vortex beams, such as Laguerre--Gaussian or Bessel modes, have the drawback that the radius of their annular intensity grows with the TC, so that beams carrying different amounts of OAM have different transverse sizes. The perfect optical vortex (POV) beam was engineered to remove this dependence. The ring radius of the POV beam is fixed by construction and does not depend on the TC~\cite{Ostrovsky2013}. The invariance is not exact, since the ring width still increases with $\ell$, however, with a much smaller proportionality constant than for conventional vortex modes~\cite{Pinnell2019}. It is nevertheless sufficient to make the POV beam particularly convenient whenever the OAM must be varied without changing the spatial footprint of the beam size. This is the case in optical trapping, where the trapped particles move with a uniform angular velocity around the ring~\cite{Chen2013}, and in free-space optical communications with OAM-encoded channels~\cite{Zhu2017}. A POV beam can be understood as the Fourier transform of a Bessel--Gauss (BG) beam, whose radial wave vector sets the ring radius while the width of the Gaussian envelope determines its thickness~\cite{Vaity2015}, and it is readily obtained by Fourier transforming a field -- encoded on a spatial light modulator -- with a spherical lens ~\cite{Ostrovsky2013,GarciaGarcia2014}.

To the best of our knowledge, the recovery of a POV beam following an obstruction has not been described analytically. Its self-healing has so far been addressed numerically and experimentally~\cite{Wang2025,Wang:24}, while the analytical treatments available concern unobstructed propagation~\cite{Das2024,Das2025, DasChiral2025}. The POV beam is nevertheless a particularly convenient system for an analytical treatment of the self-healing problem, since both the beam and a Gaussian obstacle lead to Fresnel integrals that can be evaluated in a closed form. Furthermore, its ring radius is nearly independent of TC, a given obstacle removes the same portion of the ring for every TC, so that the role of the charge in the healing can be isolated, which is not trivial when the ring size itself changes with TC. Moreover, the ring radius and half-ring width of the POV beam constitute two independent degrees of freedom. Consequently, their ratio can be varied, allowing its influence on the self-healing behavior to be evaluated.

Here, we derive an analytical closed-form expression for the field of an obstructed POV beam, in which the freely propagating POV and the obstacle's contribution emerge as two distinct terms. Using this expression, we track the ring's healing during propagation for various TCs, ring radius-to-half-ring width ratios, and obstacle sizes, thereby reproducing results that were previously accessible only through numerical methods. Furthermore, using the closed-form expression, we obtain the Poynting vector of the obstructed beam, whose radial component follows the transformation of the POV beam into a BG beam, while its azimuthal component carries the light that refills the shadow. We show that the healing is governed by the ratio between the diffraction length of the obstacle and the distance at which the BG beam forms, and it is slowed down by the TC, which leaves an azimuthal modulation of the maximum-intensity ring that persists into the far field. In addition, increasing the obstacle size delays the self-healing process. This work opens the door to the study of self-healing in broadband and few-cycle POV beams, in their vector counterparts, and in high-harmonic generation.

\section{Theoretical description of the self-healing of POV beams} \label{section:theory}

We begin by considering a POV beam with TC $\ell$, ring radius $R$, and half-ring width (or Gaussian width) $\delta$. The field at the source plane i.e., at $z=0$, is written in its exact form as:
\begin{equation}
E_{POV}(r,\phi)=\exp\left[-\frac{r^2+R^2}{\delta^2}\right]  I_{\ell}\left(\frac{2rR}{\delta^2}\right) e^{i\ell \phi},
\label{eq:pov-exact-source}
\end{equation}
where $I_{\ell}(\cdots)$ is the modified Bessel function of the first kind of order $\ell$. Now, the POV beam is partially obstructed by an opaque obstacle with a circular shape and a Gaussian absorption function of characteristic size $w_0$ centered at polar position $(b,\beta)$ in the source plane. The obstructed field is modeled as:
\begin{equation}\label{eq:obstructed-source}
u(r,\phi) = E_{POV}(r,\phi)\left[1-\exp\left(-\frac{r^2+b^2-2br\cos(\phi-\beta)}{w_0^2}\right)\right].
\end{equation}

The obstructed field is then propagated to a distance $z$ in free space using the Fresnel diffraction integral in polar coordinates:
\begin{eqnarray}
\Tilde{u}(r',\phi',z) &=& \frac{k}{2\pi i z}\exp\big(ikr'^2/2z\big)\int_0^{2\pi}\int_0^\infty u(r,\phi)\exp\big(ikr^2/2z\big) \exp\left[-\frac{ikrr'}{z}\cos(\phi-\phi')\right]ds,
\label{eq:fresnel}
\end{eqnarray}
with $ds=rdrd\phi$, $k=2\pi/\lambda$ and $\lambda$ denote the total angular wave number and the wavelength of the beam, respectively. Since the Fresnel integral is linear, the two terms in the bracket of Eq.~(\ref{eq:obstructed-source}) propagate independently and the total field splits into two: $\Tilde{u}(r',\phi',z) = \Tilde{u}_{1}(r',\phi',z) - \Tilde{u}_{2}(r',\phi',z)$, with the freely-propagating field $\Tilde{u}_{1}(r',\phi',z)$ and the field containing the information of the obstacle $\Tilde{u}_{2}(r',\phi',z)$. By solving the propagation integral, we obtain:
\begin{eqnarray}\label{eq:u1}
\Tilde{u}_{1}(r',\phi',z) &=& (-1)^{\ell}\frac{k}{i z} e^{i\ell\phi'}e^{ikr'^{2}/2z} e^{-R^{2}/\delta^{2}}\frac{1}{2Q}  \exp\left[-\frac{c^{2}-(4R^{2}/\delta^{4})}{4Q}\right] I_{\ell}\left(\frac{i c R}{Q\delta^{2}}\right)
\end{eqnarray}
and:
\begin{eqnarray}\label{eq:u2}
\Tilde{u}_{2}(r',\phi',z) = \frac{k}{i z} e^{i\ell\chi}e^{ikr'^{2}/2z} e^{-b^{2}/w_0^{2}}e^{-R^{2}/\delta^{2}} \frac{1}{2B}  \exp\left[-\frac{A^{2}-(4R^{2}/\delta^{4})}{4B}\right] I_{\ell} \left(\frac{iAR}{B\delta^{2}}\right),
\end{eqnarray}
with $c=kr'/z$, $Q=1/\delta^{2}-ik/2z$, $B=1/\delta^{2}+1/w_0^{2}-ik/2z$, and $\zeta_\pm=2b/w_0^{2}\exp({\pm i\beta})-ic \exp({\pm i\phi'})$. Using these definitions, we obtain $A^{2}=-(\zeta_+ \times \zeta_-)=c^{2}-4b^{2}/w_0^{4}+(4ibc/w_0^{2})\cos(\beta-\phi')$ and $e^{i\chi}=\zeta_+/iA$, which reduces to $e^{i\phi'}$ when $b\to0$. A detailed evaluation of the radial and angular integrals in Eq.~(\ref{eq:fresnel}) is presented in the {\bf Supplementary Material}.

\section{Results and Discussion}

\begin{figure}[ht!]
    \centering
    \includegraphics[width=.7\textwidth,trim=0cm 0cm 0cm 0cm, clip]{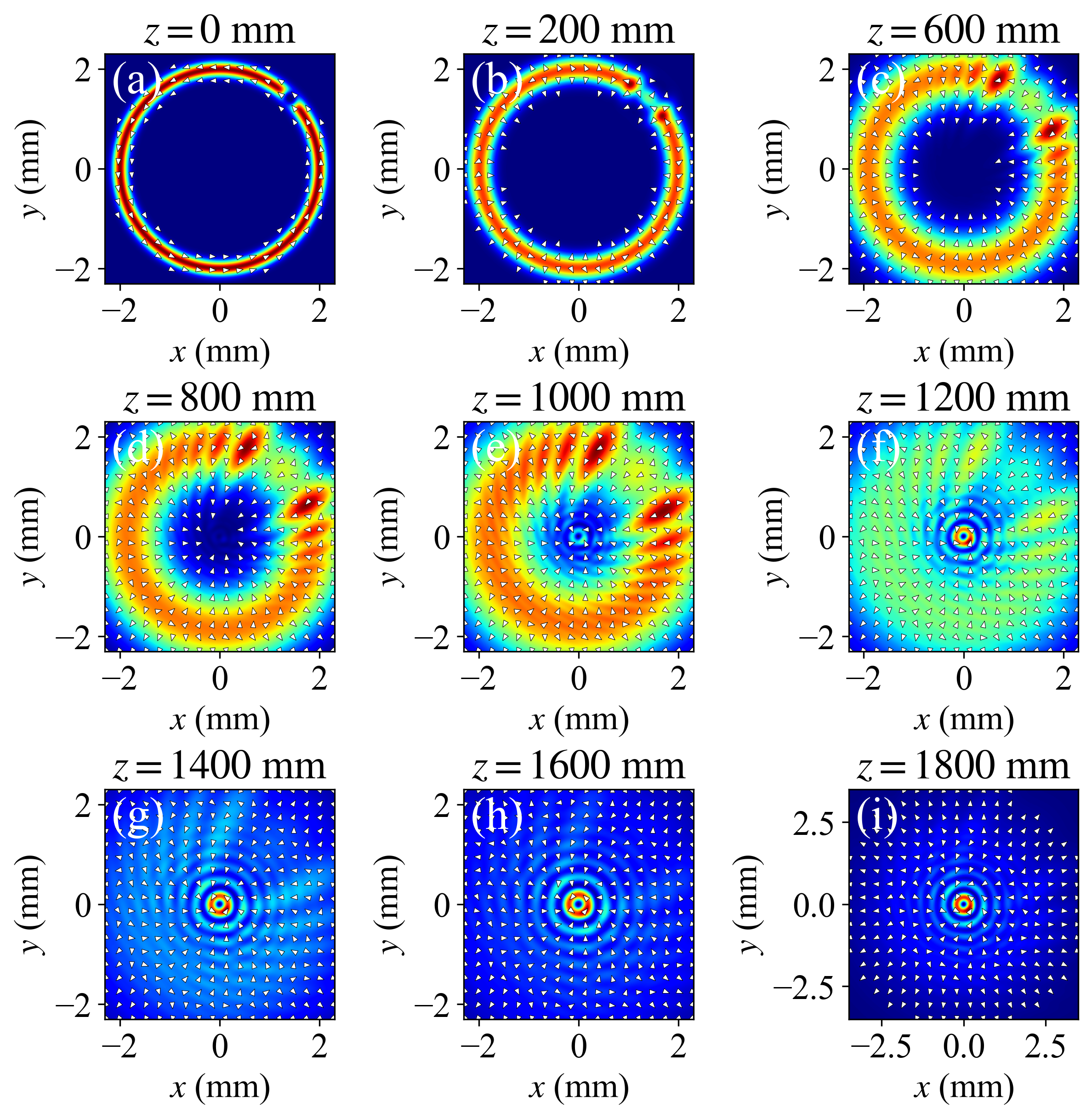}
    \caption{Evolution of the POV beam after being obstructed at the source plane. For the simulations, we use $\ell=1$, $w_{0}=0.15$~mm, $R=b=2$~mm, $\delta=0.2$~mm, $\beta=\pi/4$~radians, and $\lambda=800$~nm. The white arrows represent the flow of the Poynting vector. The results presented in the various panels illustrate the self-healing behavior of the POV beam, as well as its conversion into a BG beam at both the self-focusing stage and in the far field. Each panel is normalized to its maximum intensity.}
    \label{Fig1}
\end{figure}

An illustration of how the POV beam evolves from the source plane to the far-field after the obstacle is provided in Fig.~\ref{Fig1}. For the results presented in this figure, we use: $\ell=1$, $R=2$~mm, $b=2$~mm, $\delta=0.2$~mm, $\lambda=800$~nm, $w_{0}=0.15$~mm, and $\beta=\pi/4$~radians (or 45{$^{\circ}$}). The choice of $R$ and $\delta$ ensures that the ratio $R/\delta$ remains sufficiently greater than $1$, a necessary condition for constructing POV beams. It is evident from Fig.~\ref{Fig1} that when an obstacle is located at 45$^{\circ}$ on the ring, the POV beam exhibits self-healing behavior while transforming into a BG beam. This evolution of the POV beam into a BG beam adheres to its free-space propagation description, in which the POV beam approximately preserves its size and intensity up to its Rayleigh range ($z_{R}=k \delta^{2}/2 = 157.08$~mm in this case). Beyond this range, the beam gradually undergoes self-focusing, characterized by a significant reduction in the dark core size, an enhancement in beam intensity, and a transformation of the initial single-ring POV beam into a multi-ring BG beam. The beam profiles at various distances, shown in Fig.~\ref{Fig1}, demonstrate how the energy or intensity is redistributed within the beam during its propagation, filling in the obstructed or shadowed region -- depicted as a discontinuity in the maximum-intensity ring in Fig.~\ref{Fig1}(a) -- to form a continuous maximum-intensity ring, as shown in Figs.~\ref{Fig1}(g)-(i). Before the self-focusing stage, the light that enters the shadow only partially fills it, and the maximum-intensity ring remains interrupted at the position of the obstacle, in agreement with the observations of Ref.~\cite{Wang:24}. The ring becomes nearly continuous at the self-focusing stage, and its intensity distribution approaches that of the unobstructed beam as the propagation continues towards the far field. The interference ripples that accompany the self-focusing stage also fade during this approach.

\begin{figure}[ht!]
    \centering
    \includegraphics[width=.7\textwidth,trim=0cm 0cm 0cm 0cm, clip]{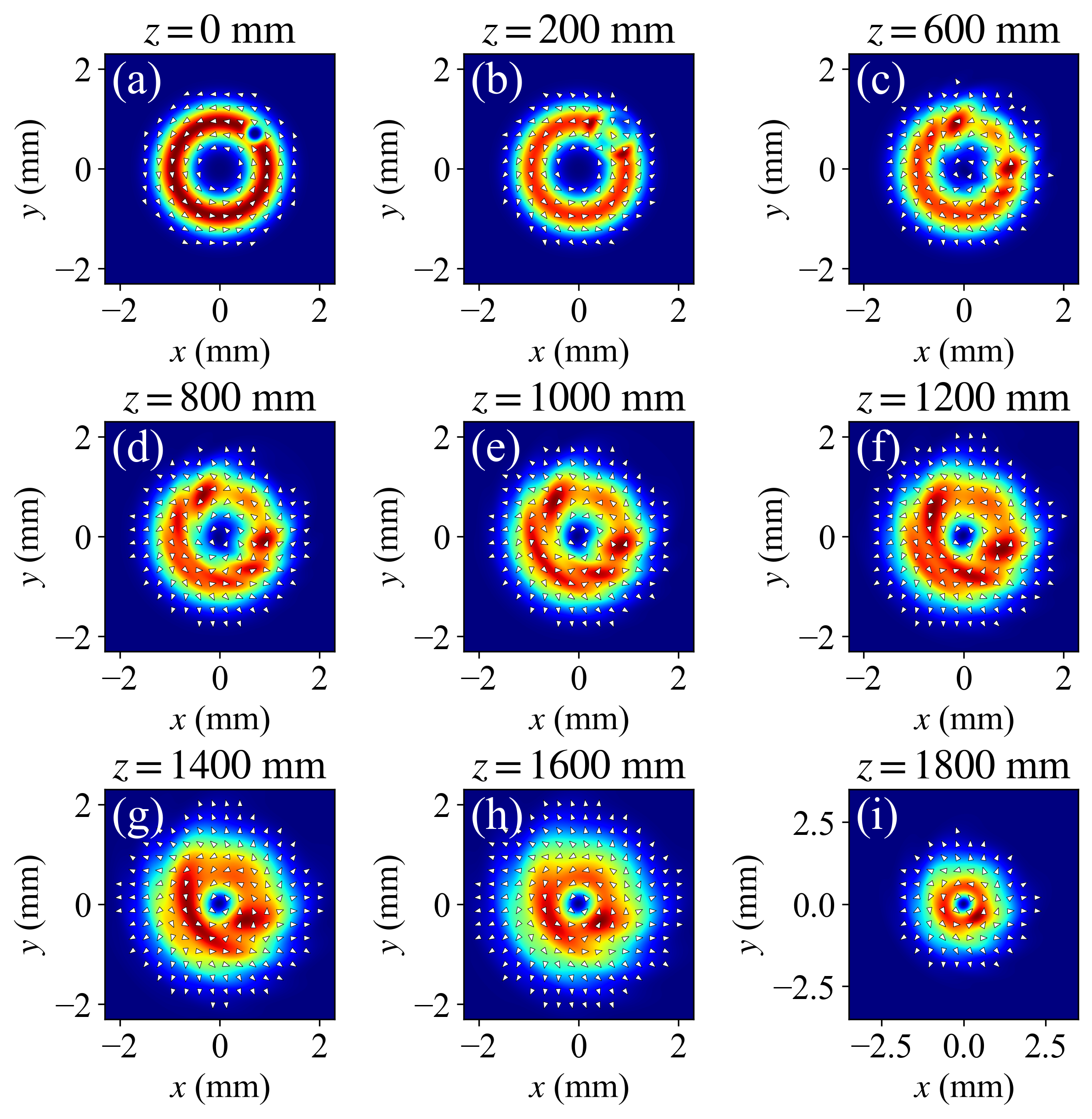}
    \caption{The same as Fig.~\ref{Fig1}, but with $R=b=1$~mm and $\delta=0.5$~mm. A reduction in $R/\delta$ from $10$ in Fig.~\ref{Fig1} to $2$ in the present case weakens the self-focusing effect, which is evidenced by a substantial decrease in the number of far-field intensity rings compared with Fig.~\ref{Fig1}.} 
    \label{Fig2}
\end{figure}

A reduction in the ring radius-to-half-ring width ratio ($R/\delta$), which controls the self-focusing of the POV beam~\cite{Wang:24}, from $10$ in Fig.~\ref{Fig1} to $2$ in Fig.~\ref{Fig2}, results in the following: (i) the number of less-intense, off-axis rings surrounding the maximum-intensity ring decreases, (ii) the self-focusing effect weakens, and (iii) the BG beam forms at a relatively larger distance, while the healing process remains similar to that in Fig.~\ref{Fig1}. From Eq.~(\ref{eq:zbg}) in Subsection~\ref{sec:poynting}, the distance at which the BG beam forms increases from $z_{\rm BG}\simeq1563$~mm in Fig.~\ref{Fig1} to $z_{\rm BG}\simeq1700$~mm in Fig.~\ref{Fig2}. Consequently, unlike in Fig.~\ref{Fig1}, the BG beam has not yet formed at $z=1600$~mm. Although the multi-ring BG intensity pattern is clearly visible in Fig.~\ref{Fig1}, it is hardly visible in Fig.~\ref{Fig2}. Additionally, the intensity distribution of the beam exhibits asymmetry even within the maximum-intensity ring in the far field, in contrast to the nearly perfect symmetry of the maximum-intensity ring shown in Fig.~\ref{Fig1}. All these distinct features are attributed to the reduced value of $R/\delta$. 

\begin{figure}[ht!]
    \centering
    \includegraphics[width=.7\textwidth,trim=0cm 0cm 0cm 0cm, clip]{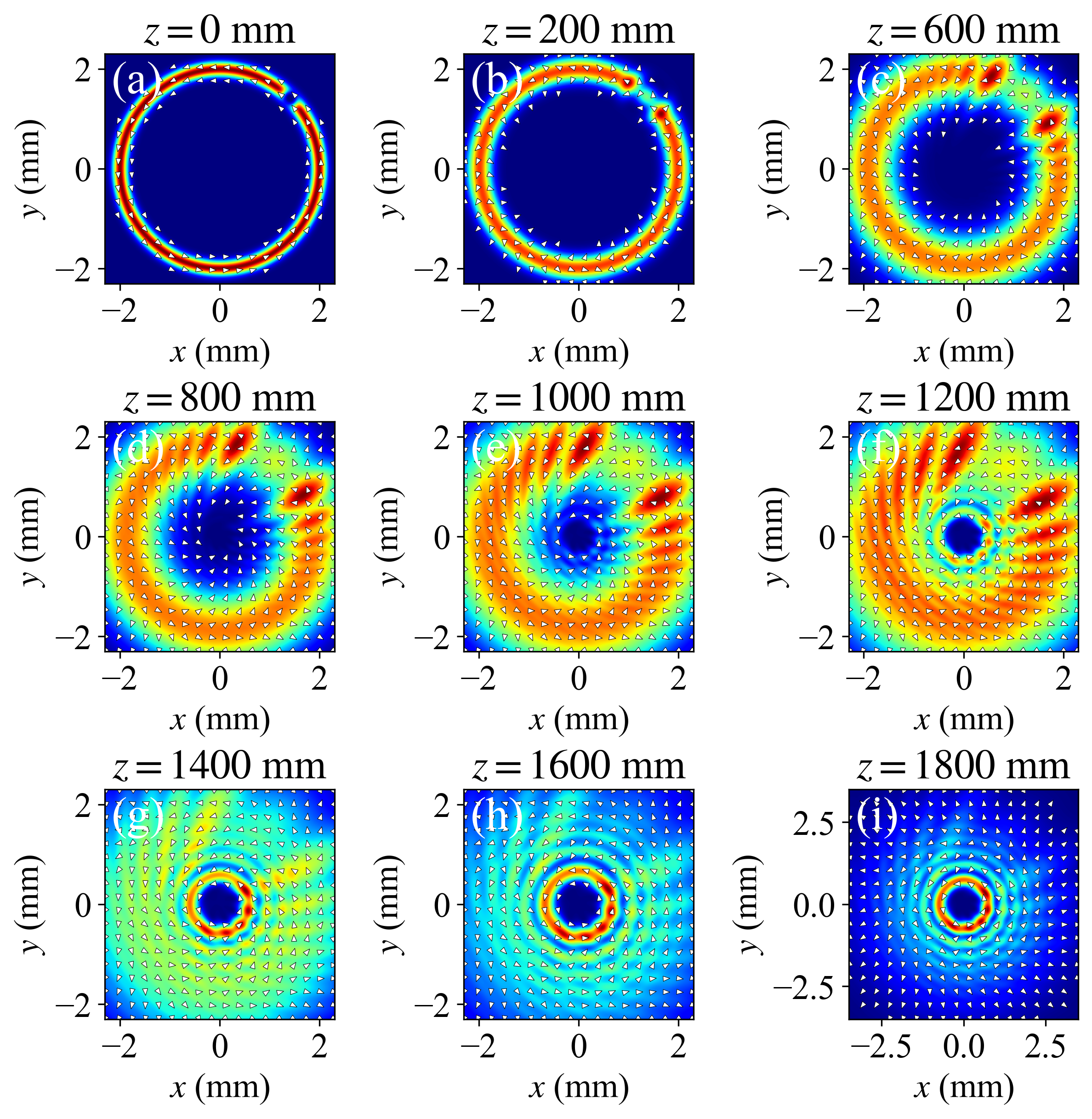}
    \caption{The same as Fig.~\ref{Fig1}, but with $\ell=5$. Increasing the TC broadens both the beam size and the dark core size, at the self-focusing stage as well as in the far field, and leaves an azimuthal modulation of the maximum-intensity ring on the side of the obstacle.}
    \label{Fig3}
\end{figure}

Furthermore, increasing the TC modifies the propagating beam characteristics in the self-focusing stage and in the far field. Particularly, with an increase in the TC, the size of the dark core increases, the beam expands in size, and the peak intensity reduces (when observed in an unnormalized intensity scale). An example of the self-healing of a POV beam with a TC of $\ell=5$ is shown in Fig.~\ref{Fig3}. A comparison with Fig.~\ref{Fig1} reveals that the TC modifies the healing process as well, even for such a small obstacle size. For $\ell=1$, the maximum-intensity ring is continuous and nearly uniform starting from $z\approx1400$~mm, whereas for $\ell=5$ it retains an azimuthal modulation on the obstacle side up to $z=1800$~mm. Although the interference ripples are barely discernible at $z=1800$~mm in Fig.~\ref{Fig1}, they are distinctly visible in Fig.~\ref{Fig3}.

Moreover, the size of the obstacle plays a critical role in the self-healing of POV beams -- particularly in determining where the maximum-intensity ring becomes continuous and how much the recovered intensity deviates from its value at the source plane. This dependence is explicitly captured by Eqs.~(4) and ~(5). The two terms of $\Tilde{u}(r',\phi',z)=\Tilde{u}_{1}(r',\phi',z)-\Tilde{u}_{2}(r',\phi',z)$ share nearly the same structure and differ only in the parameter that controls their diffraction, $Q=1/\delta^{2}-ik/2z$ for the freely-propagating term, $\Tilde{u}_{1}(r',\phi',z)$, and $B=Q+1/w_{0}^{2}$ for the obstacle term, $\Tilde{u}_{2}(r',\phi',z)$. Following the analysis presented in Ref.~\cite{Chu2012} for the zeroth- and higher-order Bessel beams, here $\Tilde{u}_{2}(r',\phi',z)$ describes the transmission of a POV beam through a Gaussian aperture of size equal to the size of the obstacle, and $B$ shows that it diffracts with an effective radial width $(1/\delta^{2}+1/w_{0}^{2})^{-1/2}$, always narrower than the ring. The obstacle term, therefore, spreads faster than the freely propagating term and its amplitude on the ring decreases. Once it has become negligible, the subtraction no longer carves the shadow and the ring is restored. For a small obstacle, the term $1/w_{0}^{2}$ dominates $B$, the obstacle term spreads rapidly, and the healing is fast. As the obstacle size grows, the ring width takes over in $B$, which approaches $Q$, the two terms diffract at nearly the same rate, and the cancellation persists over a longer propagation, delaying the healing (see the {\bf Supplementary Material} for results on the influence of the obstacle size on the self-healing of POV beams). 

\subsection{Poynting Vector analysis} \label{sec:poynting}

The mechanism behind the self-healing of POV beams is made explicit by their energy flow analysis via computation of the Poynting vector. The Poynting vector typically represents the directional energy flux of an electromagnetic field. Leveraging the closed-form expression derived for the complex field amplitude of a partially obstructed POV beam in Section~\ref{section:theory}, we analytically calculate the Poynting vector. In the paraxial regime, the time-averaged Poynting vector is defined as~\cite{Chu2012,Broky2008}:
\begin{equation}
\mathbf{S}=S_z\hat{\mathbf{e}}_{z}+\mathbf{S}_\perp=\frac{1}{2\eta_0}|\Tilde{u}|^{2}\hat{\mathbf{e}}_{z}
+\frac{i}{4\eta_0 k}\left[\Tilde{u}\nabla_\perp \Tilde{u}^{*}-\Tilde{u}^{*}\nabla_\perp \Tilde{u}\right],
\end{equation}
with $\eta_0(\approx 377~\text{ohms})$ denoting the impedance of free space, $S_{z}$ and $S_{\perp}$ are the longitudinal and transverse components of the Poynting vector, respectively, and $\nabla_\perp=\hat{\mathbf{e}}_{r'}\,\partial_{r'}+\hat{\mathbf{e}}_{\phi'}\,(1/r')\partial_{\phi'}$ is the transverse gradient. For notational simplicity, we henceforth write $\Tilde{u},\Tilde{u}_{1}$, and $\Tilde{u}_{2}$ in place of $\Tilde{u}(r',\phi',z), \Tilde{u}_{1}(r',\phi',z)$, and $\Tilde{u}_{2}(r',\phi',z)$, respectively. Using $\Tilde{u}\nabla_\perp \Tilde{u}^{*}-\Tilde{u}^{*}\nabla_\perp \Tilde{u}=-2i\,\mathrm{Im}(\Tilde{u}^{*}\nabla_\perp \Tilde{u})$ together with $\mathrm{Im}(\Tilde{u}^{*}\partial \Tilde{u})=|\Tilde{u}|^{2}\,\mathrm{Im}(\partial\ln \Tilde{u})$, the Poynting vector of the obstructed POV beam is derived as:

\begin{eqnarray}
\mathbf{S} &=&  \frac{|\Tilde{u}|^{2}}{2\eta_{0}}\Bigg[\hat{\mathbf{e}}_{z}
+\frac{1}{k}\mathrm{Im}\left(\frac{\partial\ln \Tilde{u}}{\partial r'}\right)\hat{\mathbf{e}}_{r'} 
 +\frac{1}{kr'}\mathrm{Im}\left(\frac{\partial\ln \Tilde{u}}{\partial\phi'}\right)\hat{\mathbf{e}}_{\phi'}\Bigg]
\nonumber \\
&=&\frac{|\Tilde{u}_1-\Tilde{u}_2|^{2}}{2\eta_{0}}\Bigg[\hat{\mathbf{e}}_{z}
+\frac{1}{k}\mathrm{Im}\left(\frac{\Tilde{u}_{1}D^{(1)}_{r'}-\Tilde{u}_{2}D^{(2)}_{r'}}{\Tilde{u}_{1}-\Tilde{u}_{2}}\right)\hat{\mathbf{e}}_{r'} + \frac{1}{kr'}\,\mathrm{Im}\left(\frac{\Tilde{u}_{1}D^{(1)}_{\phi'}-\Tilde{u}_{2}D^{(2)}_{\phi'}}{\Tilde{u}_{1}-\Tilde{u}_{2}}\right)\hat{\mathbf{e}}_{\phi'}\Bigg],
\end{eqnarray}

with $\Tilde{u}=\Tilde{u}_1-\Tilde{u}_2$ given by Eqs.~(4) and~(5), $D^{(j)}_{r'}=\partial\ln \Tilde{u}_j/\partial r'$, and $D^{(j)}_{\phi'}=\partial\ln \Tilde{u}_j/\partial\phi'$, with $j=1,2$, whose explicit forms are given in the {\bf Supplementary Material}. In the unobstructed beam, the azimuthal coordinate enters $\Tilde{u}_1$ only through the phase term $e^{i\ell\phi'}$, so that $\partial\ln \Tilde{u}_1/\partial\phi'=i\ell$ and $S_{\phi'}=\ell|\Tilde{u}_1|^{2}/2\eta_0kr'$. This shows that the energy is circulated about the axis at a rate dictated by the TC $\ell$. The obstacle destroys this azimuthal symmetry, and the energy flow of the obstructed beam is then guided simultaneously by the evolution of the POV towards the BG beam and by the self-healing, each of them carried by a different component of $\mathbf{S}$. The evolution towards the BG beam is governed by the radial component of $\mathbf{S}$. Using the asymptotic expansion of $I_\ell(x_1)$, with $x_1=icR/(Q\delta^2)$, the dominant term of Eq.~(\ref{eq:u1}) gives $|\Tilde{u}_1|^2\propto\exp[-2(r'-R)^2/\delta^2(z)]$, up to a slowly varying prefactor, with $\delta(z)=\delta[1+(z/z_R)^2]^{1/2}$ (see the {\bf Supplementary Material}). This Gaussian ring remains centered at $r'=R$ and only broadens with $z$, as long as the contribution from the opposite side of the ring is negligible, as discussed below. Accordingly, the radial component of the Poynting vector, $S_{r'}$, points outwards on the outer part of the ring and inwards on its inner part. The self-healing, instead, is governed by the azimuthal component of $\mathbf{S}$. From energy conservation, the power contained in an angular part extending over all radii can only change through $S_{\phi'}$, i.e., through the flow across the azimuthal boundaries of the part, since the radial flux vanishes at $r'=0$ and $r'\to\infty$. The departure of $S_{\phi'}$ from its unobstructed value therefore measures the transport that refills the part shadowed by the obstacle.

The two processes initially proceed independently, until the inner part of the ring reaches approximately the beam axis. This occurs when the half-width of the ring becomes comparable to its radius, $\delta(z)\simeq R$. From $\delta(z_{\rm BG})=R$, we define the approximate distance around which the BG beam forms:
\begin{equation}
z_{\rm BG}=\frac{k\delta}{2}\sqrt{R^{2}-\delta^{2}}\simeq\frac{kR\delta}{2},
\label{eq:zbg}
\end{equation}
where the approximation holds for $R\gg\delta$. In Eq.~(\ref{eq:zbg}), only the zeroth-order term in the expansion is considered, since for the values of $R$ and $\delta$ employed in this study, its magnitude is substantially greater than that of the first-order term. Beyond $z=z_{\rm BG}$, the field at each azimuth $\phi'$ receives contributions from opposite points of the ring, at $\phi'$ and $\phi'+\pi$, whose interference produces the BG profile. The obstruction at azimuth $\beta$ therefore affects not only the healing  of the shadow around $\beta$, but also the field around the opposite azimuth $\beta+\pi$. In the far field, where the two contributions have equal weight, the missing contribution from the obstructed part of the ring is shared equally between these two azimuthal regions. Thus, the power within the azimuthal range of the obstacle and within the opposite range centered at $\beta+\pi$ is reduced by the same amount relative to the unobstructed beam.

The healing is governed by two characteristic distances, $z_{\rm BG}$ and the diffraction length of the obstacle. Along the ring, the POV is uniform, so the obstacle term has the width $w_0$ of the obstacle in that direction, and its diffraction length is $z_{\rm obs}=kw_0^2/2$. Their ratio is $z_{\rm obs}/z_{\rm BG}=w_0^2/(\delta\sqrt{R^2-\delta^2})\simeq w_0^2/(R\delta)$ (only the zeroth-order term in the expansion is considered here). When $w_0^2\ll R\delta$, the obstacle term diffracts away before the BG beam forms, and most of the shadow is refilled locally. Conversely, when $w_0^2\gtrsim R\delta$, the BG beam forms before the obstacle term has decayed, so most of the healing  occurs in the BG regime. Figure~\ref{Fig1} shows the energy flow evolving for different propagation distances. Close to the obstacle plane, the flow circulates along the ring and spreads radially from its crest, while light enters the shadow through both of its edges. At larger distances, the inward flow reaches the axis and forms the inner rings of the BG beam, by which point most of the shadow has already been refilled.

\subsection{Intensity variations and self-focusing}

\begin{figure}[ht!]
    \centering
    \includegraphics[width=1\linewidth]{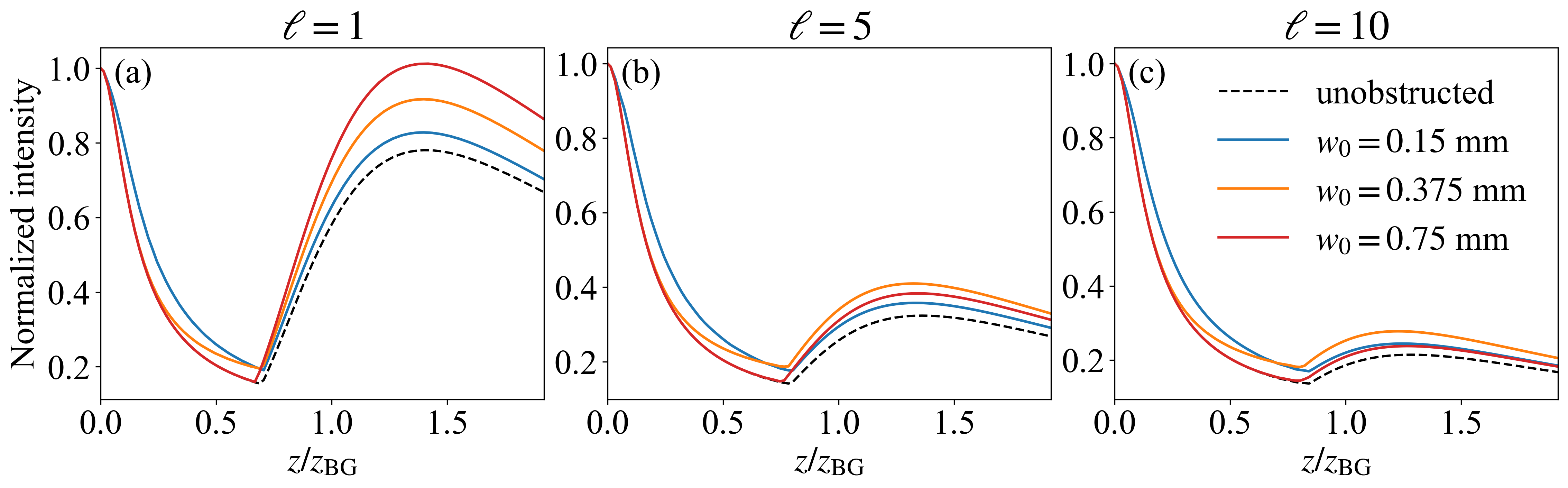}
    \caption{Peak intensity of the beam after being obstructed normalized to the peak intensity of the unobstructed source, $\mathcal{I}$, as a function of ($z/z_{\rm BG}$) for: (a) $\ell=1$, (b) $\ell=5$, and (c) $\ell=10$. Here, dashed lines correspond to the unobstructed beam and solid lines to the obstructed beam with $w_0=0.15$~mm, $0.375$~mm, and $0.75$~mm. In all cases, $R=b=2$~mm, $\delta=0.2$~mm, $\beta=\pi/4$~radians, and $\lambda=800$~nm, so that $z_{\rm BG}=1563$~mm.}
    \label{Fig_peak}
\end{figure}
To follow the self-focusing behavior of the beam and its intensity variations along propagation, we evaluate the peak intensity of the beam in each transverse plane, normalized to the peak intensity of the unobstructed source
\begin{equation}
\mathcal{I}(z)=\frac{\max_{r',\phi'}|\Tilde{u}(r',\phi',z)|^{2}}{\max_{r}|E_{POV}(r,\phi)|^{2}},
\label{eq:peak}
\end{equation}
for the unobstructed and the obstructed beams as a function of $z/z_{\rm BG}$. An example of the results is presented in  Fig.~\ref{Fig_peak} for $\ell=1$ in (a), $\ell=5$ in (b), and $\ell=10$ in (c). For the unobstructed beam, $\mathcal{I}$ first decreases as the beam propagates, until the maximum of the intensity moves from the POV ring to the main ring (the first ring surrounding the central dark core) of the BG beam. This transition appears as a kink in the curves, at $z\simeq0.69z_{\rm BG}$ for $\ell=1$. A similar criterion, $\delta(z_f)=R/1.5$, was introduced in Ref.~\cite{Wang:24} to estimate the onset of the self-focusing stage, which gives $z_f\simeq z_{\rm BG}/1.5\simeq0.67z_{\rm BG}$ for $R\gg\delta$, in agreement with the position of the kink in Fig.~\ref{Fig_peak}. Beyond this point, the peak intensity increases again and reaches a maximum, which we identify as the self-focusing position, at $z\simeq1.41z_{\rm BG}$ for $\ell=1$. Here the beam intensity is $\mathcal{I}\simeq0.8$. Increasing the TC moves the kink to larger distances, $z\simeq0.78z_{\rm BG}$ and $0.84z_{\rm BG}$ for $\ell=5$ and $10$, respectively. For the same TC values, the self-focusing position moves closer to the source plane, $z\simeq1.36z_{\rm BG}$ and $1.28z_{\rm BG}$, while the maximum of $\mathcal{I}$ decreases to $0.32$ and $0.21$, respectively. This reduction follows from the radius of the main ring of the BG beam, which increases with $\ell$, so that the power is distributed over a larger circumference. The obstacle size has little influence in the self-focusing position for all the cases considered. Furthermore, the results presented in Fig.~\ref{Fig_peak} show that $z_{\rm BG}$ provides a good estimate of the distance around which the BG beam forms, since the transition from the POV ring to the main ring of the BG beam and the self-focusing maximum occur around this value for all the TC values considered.

\subsection{Quantification of the self-healing}

\begin{figure}[ht!]
    \centering
    \includegraphics[width=\linewidth]{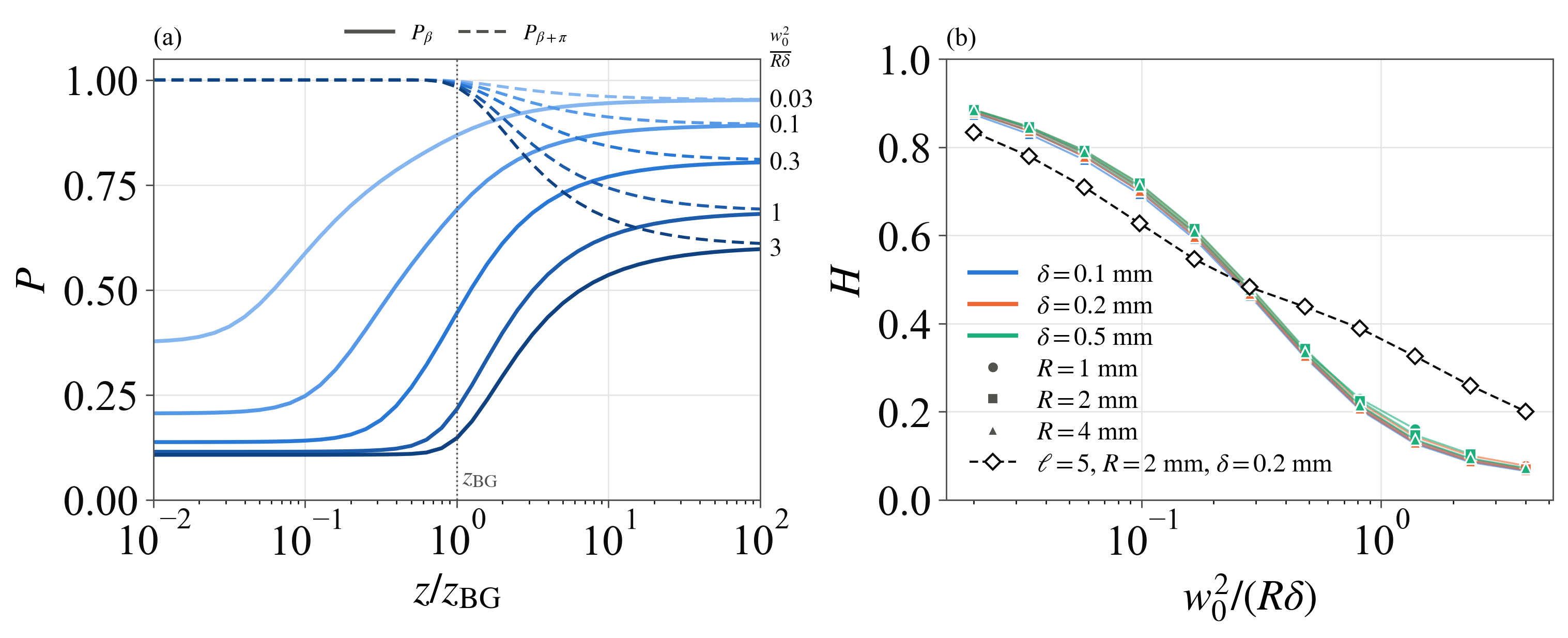}
    \caption{(a) Power crossing the region of the obstacle, $P_\beta$ (solid), and the opposite region, $P_{\beta+\pi}$ (dashed), relative to the unobstructed beam, as a function of ($z/z_{\rm BG}$) for $R=2$~mm, $\delta=0.2$~mm, and $\ell=1$. The dotted line marks $z=z_{\rm BG}$. (b) Local healing fraction $H$ as a function of $w_0^2/(R\delta)$ for $\ell=1$ (filled symbols) and $\ell=5$ (open diamonds). In all cases, $b=R$, $\beta=\pi/4$~radians, and $\lambda=800$~nm.}
    \label{Fig5}
\end{figure}
Quantitative measures of self-healing have been proposed based on the comparison between the obstructed and the unobstructed beams~\cite{ChuWen2014,Aiello2017,Wang2025}. The degree of self-healing, shown in Ref.~\cite{Aiello2017}, compares the two fields within the region shadowed by the obstacle, and Ref.~\cite{Wang2025} uses the ratio between the obstructed and unobstructed intensities of a POV. The healing can be quantified through the energy conservation law: $\partial_z S_z+\nabla_\perp\cdot\mathbf{S}_\perp=0$. Integrating it over the region $W_\gamma$ ($W_\gamma=\{(r',\phi'):\ |\phi'-\gamma|\le w_0/b,\ r'\ge0\}$) bounded by the azimuths $\gamma\pm w_0/b$ and extending over all radii, one finds that the power crossing $P_\gamma$ changes with $z$ only through the azimuthal flux $S_{\phi'}$ at these two boundaries, since the radial flux vanishes at $r'=0$ and $r'\to\infty$. We define the power crossing $P_\gamma(z)$ relative to that of the unobstructed beam as:
\begin{equation}
P_\gamma(z)=\frac{\int_{W_\gamma}|\Tilde{u}_1-\Tilde{u}_2|^2\,ds}{\int_{W_\gamma}|\Tilde{u}_1|^2\,ds},
\end{equation}
with $ds=r'dr'd\phi'$ and angular differences taken modulo $2\pi$. A value $P_\gamma=1$ corresponds to a complete recovery of the power within the region. Since the obstacle absorbs part of the beam, $P_\beta$ remains below unity even in the far field. We evaluate it on the side of the obstacle, $\gamma=\beta$, and on the opposite side, $\gamma=\beta+\pi$. To distinguish the healing that takes place before the BG beam forms from the one that occurs afterwards, we further define the local healing fraction:
\begin{equation}
H=\frac{P_\beta(z_{\rm BG})-P_\beta(0)}{P_\beta(\infty)-P_\beta(0)},
\end{equation}
where $P_\beta(0)$ follows from the source field, Eq.~(2), and $P_\beta(\infty)$ from Eqs.~(4) and~(5) in the limit $z\to\infty$ at fixed $kr'/z$. Thus, $H=1$ when the whole healing of $P_\beta$ takes place before $z_{\rm BG}$, and $H=0$ when it occurs entirely in the BG regime. Figure~\ref{Fig5}(a) shows $P_\beta$ (solid) and $P_{\beta+\pi}$ (dashed) along propagation for several values of $w_0^2/(R\delta)$. On the obstacle side, $P_\beta$ starts from the fraction of the power in $W_\beta$ transmitted by the obstacle, rises, and saturates in the far field. For small obstacles, most of this rise takes place before $z_{\rm BG}$, whereas for large obstacles it begins only near $z_{\rm BG}$. The opposite side remains unaffected until $z_{\rm BG}$, after which $P_{\beta+\pi}$ decreases and approaches $P_\beta$, showing that in the far field the missing power is shared equally between both sides. Figure~\ref{Fig5}(b) shows $H$ as a function of $w_0^2/(R\delta)$ for nine combinations of $R$ and $\delta$ with $\ell=1$. All of them fall on a single curve, which approaches one for small obstacles and zero for $w_0^2\gg R\delta$, so that for this TC the fraction of the healing that occurs before the BG beam forms is set by $w_0^2/(R\delta)$ alone. For $\ell=5$, $H$ is larger than for $\ell=1$ when the obstacle is large, and it also depends on $\delta/R$ (not shown). Since $H$ is normalized to the far-field value of each beam, it measures when the recovery of $P_\beta$ takes place, and not how complete it is, which is addressed by the ring contrast below.

\subsubsection{Self-healing via the ring contrast}
\begin{figure}[ht!]
    \centering
    \includegraphics[width=\linewidth]{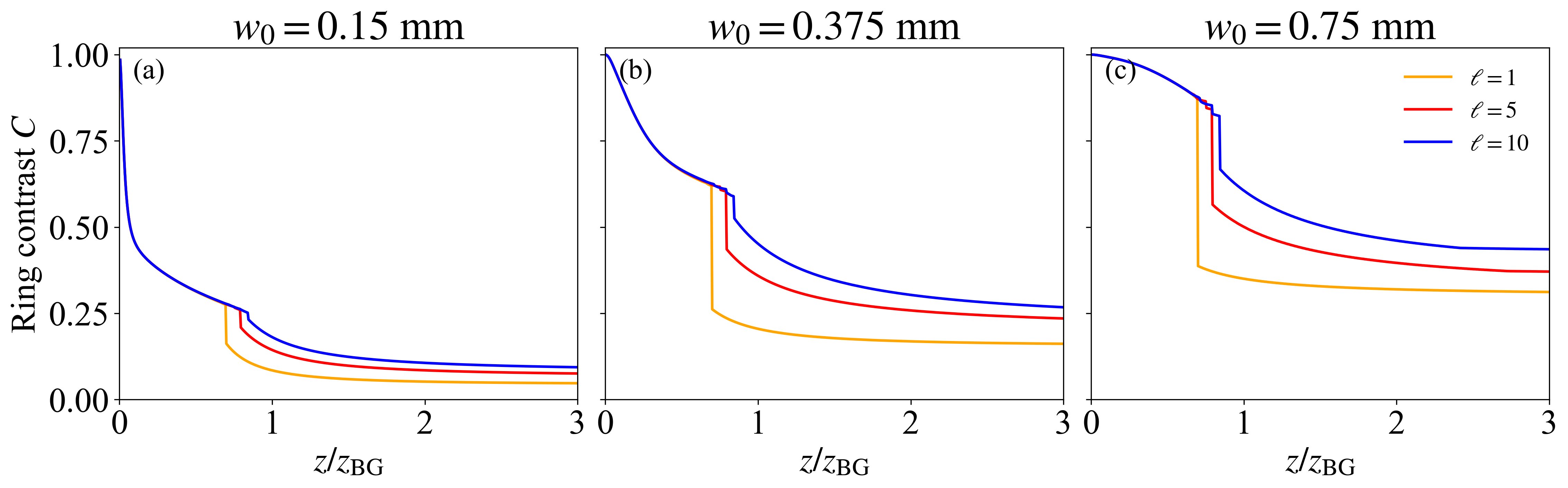}
    \caption{Ring contrast $C$, Eq.~(\ref{eq:contrast}), as a function of $z/z_{\rm BG}$ for (a) $w_0=0.15$~mm, (b) $w_0=0.375$~mm, and (c) $w_0=0.75$~mm, with $\ell=1$, $5$, and $10$. The contrast does not depend on the TC while the beam remains a POV ring, and drops when the maximum-intensity ring becomes the main ring of the BG beam. Beyond this point, the contrast increases with $\ell$ for all obstacle sizes, so that a higher TC slows down the healing and leaves a larger residual modulation of the ring in the far field. In all cases, $R=b=2$~mm, $\delta=0.2$~mm, $\beta=\pi/4$~radians, and $\lambda=800$~nm.}
    \label{Fig_contrast}
\end{figure}

To isolate the role of the TC, we quantify the azimuthal uniformity of the obstructed beam, $\Tilde{u}=\Tilde{u}_1-\Tilde{u}_2$, along its maximum-intensity ring. At each propagation distance, the radius of this ring, $r_m(z)$, is taken as the position of the maximum of $|\Tilde{u}_1|^2$, which does not depend on $\phi'$. We define the ring contrast as follows:
\begin{equation}
C(z)=\frac{\max_{\phi'}|\Tilde{u}(r_m,\phi',z)|^{2}-\min_{\phi'}|\Tilde{u}(r_m,\phi',z)|^{2}}{\max_{\phi'}|\Tilde{u}(r_m,\phi',z)|^{2}+\min_{\phi'}|\Tilde{u}(r_m,\phi',z)|^{2}}.
\label{eq:contrast}
\end{equation}
Without the obstacle, $\Tilde{u}=\Tilde{u}_1$ is uniform along this ring and $C=0$ for every $\ell$, so that $C$ measures only the modulation introduced by the obstacle. A value $C=0$ corresponds to a complete recovery of the uniformity of the ring, and $C=1$ to a ring that vanishes at some azimuth, as at the source plane. Figure~\ref{Fig_contrast} shows $C$ as a function of $z/z_{\rm BG}$ for $\ell=1$, $5$, and $10$ and three obstacle sizes. Up to the kink identified in Fig.~\ref{Fig_peak}, $C$ decreases in the same way for all TCs, so that the TC plays no role while the beam remains a POV ring. At the kink, $r_m$ moves from the POV ring to the main ring of the BG beam and $C$ drops, the drop being largest for $\ell=1$. Beyond this point, the contrast at each propagation distance increases with $\ell$, and it approaches a far-field value that also increases with $\ell$. At $z=3z_{\rm BG}$, $C\simeq0.05$, $0.08$, and $0.09$ for $\ell=1$, $5$, and $10$ with $w_0=0.15$~mm, and $C\simeq0.31$, $0.37$, and $0.44$ with $w_0=0.75$~mm. The TC therefore slows down the healing once the BG beam forms and limits the recovery of the uniformity of its main ring. In Ref.~\cite{Wang:24}, POV beams with TCs $1$ and $2$ were reported to show comparable self-healing. Our analysis of the ring contrast is consistent with this observation before the BG beam forms, where $C$ does not depend on $\ell$, and shows that a TC dependence appears afterwards and grows with $\ell$, becoming clear for the larger TCs considered here.

\section{Conclusions}

In conclusion, we have derived a closed-form expression for the Fresnel propagation of a POV beam partially obstructed by an obstacle of Gaussian profile, in which the field splits into the freely propagating POV and a term that carries the information of the obstacle. The two terms share nearly the same structure and differ only in the parameter that controls their diffraction, which makes the role of the obstacle size explicit. From the closed-form expression of the propagating field, we obtained the Poynting vector of the obstructed beam, whose transverse components separate the two processes that take place simultaneously during propagation. The radial component follows the transformation of the POV beam into a BG beam, while the azimuthal component carries the light that refills the shadow. The distance around which the BG beam forms, $z_{\rm BG}$, follows from the broadening of the ring, and the peak intensity of the beam confirms that the transition to the main ring of the BG beam and the self-focusing maximum occur around this distance for all the TCs considered. The healing is governed by the ratio between the diffraction length of the obstacle and $z_{\rm BG}$, $z_{\rm obs}/z_{\rm BG}\simeq w_0^2/(R\delta)$. For small obstacles, the shadow is refilled locally before the BG beam forms, whereas for large obstacles the healing takes place mainly in the BG regime, where the missing power is shared equally between the azimuth of the obstacle and the opposite one. The local healing fraction $H$, obtained from the energy conservation law, falls approximately on a single curve of $w_0^2/(R\delta)$ for $\ell=1$. The ring contrast shows that the TC plays no role while the beam remains a POV ring, but slows down the healing once the BG beam forms and leaves an azimuthal modulation of its main ring that persists into the far field. Since all the derived quantities follow from the closed-form field expression and its derivatives, the same approach can be applied to other obstacle positions and beam parameters without numerical propagation. The formalism could potentially be extended to obstacles of other shapes and to vector POV beams.

\begin{backmatter}

\bmsection{Acknowledgments}  
We would like to thank Dr. Wenlong Gao for the useful discussion and comments. 

\bmsection{Disclosures} The authors declare no conflicts of interest.

\bmsection{Data Availability Statement} All data generated during our investigation are available from the authors upon reasonable request.

\end{backmatter}

\bibliography{sample}

\bibliographyfullrefs{sample}


\ifthenelse{\equal{\journalref}{aop}}{%
\section*{Author Biographies}
\begingroup
\setlength\intextsep{0pt}
\begin{minipage}[t][6.3cm][t]{1.0\textwidth} 
  \begin{wrapfigure}{L}{0.3\textwidth}
    \includegraphics[width=0.3\textwidth]{john_smith.eps}
  \end{wrapfigure}
  \noindent
  {\bfseries John Smith} received his BSc (Mathematics) in 2000 from The University of Maryland. His research interests include lasers and optics.
\end{minipage}
\begin{minipage}{1.0\textwidth}
  \begin{wrapfigure}{L}{0.3\textwidth}
    \includegraphics[width=0.3\textwidth]{alice_smith.eps}
  \end{wrapfigure}
  \noindent
  {\bfseries Alice Smith} also received her BSc (Mathematics) in 2000 from The University of Maryland. Her research interests also include lasers and optics.
\end{minipage}
\endgroup
}{}

\end{document}